\pdfoutput=1
\documentclass[acmsmall,screen,nonacm]{acmart}

\newcommand{\sysname}{JSIR}

\usepackage{newunicodechar}
\newunicodechar{⊤}{\ensuremath{\top}}
\newunicodechar{⊔}{\ensuremath{\sqcup}}
\newunicodechar{↦}{\ensuremath{\mapsto}}
\newunicodechar{∼}{\ensuremath{\sim}}
\newunicodechar{≥}{\ensuremath{\geq}}
\newunicodechar{×}{\ensuremath{\times}}
\newunicodechar{↔}{\ensuremath{\leftrightarrow}}
\newunicodechar{→}{\ensuremath{\rightarrow}}
\newunicodechar{λ}{\ensuremath{\lambda}}
\newunicodechar{α}{\ensuremath{\alpha}}
\newunicodechar{²}{\ensuremath{^2}}
\newunicodechar{‑}{\mbox{-}}

\usepackage{longtable,booktabs,array,calc,adjustbox}
\providecommand{\tightlist}{\setlength{\itemsep}{0pt}\setlength{\parskip}{0pt}}
\usepackage{listings}
\definecolor{codekeyword}{HTML}{0033B3}  
\definecolor{codeop}{HTML}{7B1FA2}       
\definecolor{codestring}{HTML}{A31515}   
\definecolor{codecomment}{HTML}{4F8A4F}  
\lstdefinelanguage{jsir-javascript}{
  morekeywords={async,await,break,case,catch,class,const,continue,debugger,
    default,delete,do,else,export,extends,false,finally,for,function,if,
    import,in,instanceof,let,new,null,of,return,super,switch,this,throw,true,
    try,typeof,undefined,var,void,while,with,yield},
  sensitive=true,
  morecomment=[l]{//}, morecomment=[s]{/*}{*/},
  morestring=[b]", morestring=[b]', morestring=[b]`,
}
\lstdefinelanguage{jsir-ir}{alsoletter={.},morekeywords={jshir.if_statement,jshir.logical_expression,jshir.while_statement,jsir.assignment_expression,jsir.binary_expression,jsir.call_expression,jsir.expr_region_end,jsir.expression_statement,jsir.identifier,jsir.identifier_ref,jsir.numeric_literal,jsir.update_expression},morecomment=[l]{//},morestring=[b]"}
\lstdefinestyle{jsir-js}{language=jsir-javascript}
\lstdefinestyle{jsir-ir}{language=jsir-ir, keywordstyle=\bfseries\color{codeop}}
\lstdefinestyle{jsir-cpp}{language=C++}
\lstdefinelanguage{jsir-text}{morecomment=[l]{//}}  
\lstdefinestyle{jsir-plain}{language=jsir-text}
\AtBeginEnvironment{longtable}{\footnotesize\setlength{\tabcolsep}{4pt}}

\usepackage{tikz}
\usetikzlibrary{positioning,arrows.meta,calc,fit,backgrounds}

\setcopyright{none}

\begin{document}

\title[\sysname{}]{\sysname{}: A Reversible Intermediate Representation for JavaScript Analysis and Transformation}
\author{Zhixun Tan}
\affiliation{\institution{Google}\country{USA}}
\email{tzx@google.com}
\author{Shan Jiang}
\affiliation{\institution{Google}\country{USA}}
\email{sjiangyy@google.com}
\author{Roy Tu}
\affiliation{\institution{Google}\country{USA}}
\email{tur@google.com}
\author{Cheng Zhang}
\affiliation{\institution{Google}\country{Canada}}
\email{chengzhang@google.com}
\author{Jennifer Pullman}
\affiliation{\institution{Google}\country{Switzerland}}
\email{jpullman@google.com}
\author{Jacques Pienaar}
\affiliation{\institution{Google}\country{USA}}
\email{jpienaar@google.com}

\begin{abstract}
Many JavaScript analysis use cases, such as deobfuscation and decompilation, must produce readable JavaScript as their output, while also relying on precise dataflow analyses such as constant propagation and taint analysis.
This puts two seemingly conflicting requirements on the program representation: it should be \emph{high-level} enough to be lifted back to readable source code, and \emph{low-level} enough to support fixpoint dataflow analysis.
Existing tools choose one side: AST-based transformers lack dataflow precision, while compiler IRs discard the syntactic structure needed to regenerate source.

We present \sysname{}, an MLIR-based intermediate representation for JavaScript that achieves both goals.
\sysname{} maps nearly one-to-one to the JavaScript AST: expressions and simple statements are flattened into SSA form, exposing use-def chains, while control-flow constructs are modeled as operations holding MLIR regions, preserving the original nesting, source locations, and comments.
This makes \sysname{} fully liftable back to the AST -- and therefore to source code -- while remaining amenable to fixpoint dataflow analysis.
On top of \sysname{} we build a flow-sensitive, conditional dataflow analysis framework that supports sparse and dense lattice states simultaneously, and a \emph{constant propagation analysis with dynamic execution}, which concretely executes designated JavaScript functions (such as decoder functions) in an embedded JavaScript engine during the static fixpoint computation -- the key primitive for deobfuscation.

We evaluate \sysname{} on 37,314 real-world and benchmark JavaScript files: 99.99\% of the parsed files round-trip through \sysname{} to a structurally identical AST.
On 1,000 obfuscated programs, constant propagation with dynamic execution recovers 99.0\% of the obscured constants, compared with 47.5\% for a widely used rule-based deobfuscator.

\sysname{} is open source, and is used in production for LLM-guided deobfuscation~\cite{ref:cascade} and Hermes bytecode decompilation.
\end{abstract}



\maketitle

\hypertarget{sec:intro}{%
\section{Introduction}\label{sec:intro}}

JavaScript is the dominant language of the web and increasingly of mobile and server applications, which makes it both a critical analysis target and a popular malware delivery vehicle~\cite{ref:zozzle,ref:revolver}.
Malware detection needs dataflow analyses such as taint tracking and constant propagation; deobfuscation must \emph{rewrite} a program and emit readable JavaScript; and decompilation, for example of Hermes~\cite{ref:hermes} bytecode in React Native applications, must raise a low-level representation back to source code.

These use cases pull a program representation in opposite directions.
Use cases that output source code -- deobfuscation, refactoring, decompilation -- require a representation \emph{high-level} enough to be lifted back to readable source code, preserving control-flow structures, comments, and source positions.
Dataflow use cases -- taint analysis, constant propagation, dead-code detection -- require a representation \emph{low-level} enough to expose a control-flow graph (CFG) and explicit evaluation order.

Existing JavaScript tools pick one side of this trade-off.
AST-level transformers such as Babel~\cite{ref:babel} preserve source structure faithfully, but offer no dataflow framework: analyses are ad-hoc tree walks that re-implement scoping, evaluation order, and control-flow reasoning per pass, and flow-sensitive reasoning is impractical.
JavaScript engines such as V8 and Hermes~\cite{ref:hermes} lower the program to bytecode and optimizing IRs with explicit CFGs, which suit fixpoint analysis, but the lowering discards the source structure, so the engines cannot lift the IR back to JavaScript.
Static analyzers such as TAJS~\cite{ref:tajs} and JSAI~\cite{ref:jsai} make the same choice.
Closure Compiler~\cite{ref:closure-compiler} takes a middle path: it keeps the AST and builds a CFG on top of it for its dataflow analyses, as Clang does for C/C++.
This works, but every analysis must map between the two views, and the AST nodes do not explicitly expose evaluation order.

We present \sysname{}, an MLIR~\cite{ref:mlir} dialect for JavaScript that satisfies both requirements in a single IR.
\sysname{} maintains a nearly one-to-one mapping with the Babel AST: every expression and statement node corresponds to one IR operation, and control-flow constructs (\texttt{if}, \texttt{while}, short-circuit operators, \ldots) are modeled as operations holding MLIR \emph{regions} rather than being lowered to branches between basic blocks.
Expressions and simple statements without control flow are flattened into SSA form~\cite{ref:ssa} within blocks, exposing use-def chains, while the region structure preserves the original nesting.
The placement of code in regions encodes evaluation semantics: sub-expressions evaluated unconditionally appear as SSA operands, while sub-expressions evaluated conditionally or repeatedly (loop conditions, short-circuit right operands) appear as regions.
The result is an IR that supports standard fixpoint dataflow analysis and is fully liftable back to the AST.

On top of \sysname{} we provide a flow-sensitive, conditional dataflow analysis API built on the MLIR dataflow framework, with two usability improvements: a single analysis can maintain sparse (per-SSA-value) and dense (per-program-point) lattice states simultaneously, and state updates automatically schedule dependent operation visits.
The framework's flagship client is \emph{constant propagation with dynamic execution}: it loads designated JavaScript functions into an embedded QuickJS~\cite{ref:quickjs} engine and concretely evaluates calls to them during the static fixpoint computation -- for deobfuscation, the designated functions are the obfuscator's decoders, so one pass recovers the plaintext of every obfuscated string.
This hybrid static--dynamic analysis is the core of a production deobfuscation system that uses an LLM to identify the decoders~\cite{ref:cascade}.

This paper makes the following contributions:

\begin{enumerate}
\def\labelenumi{\arabic{enumi}.}
\tightlist
\item
  The design of a \emph{reversible} IR for JavaScript: a region-based MLIR dialect with a nearly one-to-one AST mapping that supports lossless lifting back to source, including the key design decisions -- statement-rooted use-def lifting, explicit l-value/r-value operations, and evaluation-aware region placement (Section~\ref{sec:ir-design}).
\item
  A flow-sensitive, conditional dataflow analysis framework over region-based IR, supporting simultaneous sparse and dense states, and constant propagation with dynamic execution, which executes designated JavaScript functions in an embedded engine during fixpoint analysis (Sections~\ref{sec:dataflow} and~\ref{sec:deobfuscation}).
\item
  An evaluation of round-trip fidelity, analysis capability on obfuscated code, and performance, together with deployment case studies in LLM-guided deobfuscation and bytecode decompilation (Section~\ref{sec:evaluation}).
\end{enumerate}

\sysname{} is open source under the Apache 2.0 license; its source code is available at \url{https://github.com/google/jsir}.

\hypertarget{sec:background}{%
\section{Background and Motivation}\label{sec:background}}

\hypertarget{sec:use-cases}{%
\subsection{JavaScript Analysis Use Cases}\label{sec:use-cases}}

\paragraph{Deobfuscation}

Obfuscated code is widespread on the real web~\cite{ref:obfuscation-in-the-wild}, and commodity obfuscators~\cite{ref:javascript-obfuscator} rewrite programs to hide intent using the classic obfuscating transformations~\cite{ref:obfuscation-taxonomy}: strings are encoded and routed through decoder functions, identifiers are mangled, control flow is flattened, and expressions are split with comma operators and \texttt{void} tricks.
Deobfuscation is fundamentally a source-to-source transformation: the output must be valid, \emph{readable} JavaScript suitable for human analysts and downstream detectors.
Rule-based deobfuscators~\cite{ref:restringer} encode hundreds of pattern-matching rules that obfuscators quickly evade -- and malicious code can also be disguised as benign code~\cite{ref:hidenoseek}; recent work instead combines an LLM that identifies the obfuscation \emph{infrastructure} with deterministic IR transformations that do the heavy rewriting~\cite{ref:cascade}.
The IR transformations must be sound and the result must lift back to source.

\paragraph{Decompilation}

React Native applications increasingly ship JavaScript as Hermes~\cite{ref:hermes} bytecode.
Auditing such applications requires lifting bytecode back to source.
A decompiler needs a high-level IR as its \emph{target}: one expressive enough to represent reconstructed control-flow structures and liftable to an AST for code generation.

\paragraph{Malware detection}

Detecting malicious JavaScript~\cite{ref:zozzle,ref:jstap} requires semantic analyses -- taint tracking from untrusted sources to sensitive sinks, constant propagation to expose hidden URLs and API names -- that are only sound with a precise model of evaluation order and control flow, i.e., classic fixpoint dataflow analysis.

Each use case needs a different combination of these requirements: decompilation needs output as source, malware detection needs dataflow precision, and deobfuscation needs both, because it uses constant propagation to compute the hidden values and then emits the result as source.
\sysname{}'s goal is to serve all of them with one IR.

\hypertarget{sec:mlir}{%
\subsection{MLIR}\label{sec:mlir}}

MLIR~\cite{ref:mlir} is a compiler infrastructure for defining domain-specific IRs (\emph{dialects}).
A dialect defines a set of \emph{operations}; each operation consumes and produces typed SSA \emph{values}, carries static \emph{attributes}, and may contain \emph{regions} -- nested lists of basic blocks.
Regions are the key MLIR feature for \sysname{}: they allow an operation such as ``\texttt{if}-statement'' to literally \emph{contain} the code of its branches, preserving structured control flow inside an SSA IR instead of lowering it to branches between blocks.
MLIR additionally provides reusable infrastructure that \sysname{} inherits: declarative operation definitions (TableGen), source-location tracking on every operation, a pass manager, and a dataflow analysis framework with worklist scheduling, on which \sysname{}'s dataflow analysis API (Section~\ref{sec:dataflow}) is built.

\hypertarget{sec:reversibility-problem}{%
\subsection{The Reversibility Problem}\label{sec:reversibility-problem}}

Why not use a conventional CFG-based IR and ``decompile'' it back to source after transformation?
Because conventional lowering is lossy in ways that compound:

\begin{enumerate}
\def\labelenumi{\arabic{enumi}.}
\tightlist
\item
  \emph{Control flow.} Once \texttt{if}/\texttt{while}/\texttt{for}/\texttt{switch} become conditional branches between basic blocks, recovering the original constructs is a structuring problem with heuristic solutions~\cite{ref:no-more-gotos}; the regenerated program may be semantically equivalent yet structurally unrecognizable -- unacceptable when a human analyst must read the output, or when only a small part of the program should change.
\item
  \emph{Short-circuit evaluation.} Expressions like \texttt{a\ \&\&\ b()} and \texttt{c\ ??\ d} contain internal control flow; lowering them to blocks dissolves the expression boundary, and re-forming idiomatic expressions afterwards is again heuristic.
\end{enumerate}

\sysname{} avoids structuring altogether: the IR never discards the structure in the first place.
The cost is that analyses must handle region-based control flow rather than a flat CFG; Section~\ref{sec:dataflow} shows this cost is modest and pays for itself in conditional (dead-branch-pruning) analysis.

\hypertarget{sec:overview}{%
\section{System Overview}\label{sec:overview}}

\begin{figure}[t]\centering
\begin{adjustbox}{max width=\linewidth}\begin{tikzpicture}[
    font=\small,
    stage/.style={draw=black!70, fill=white, rounded corners=3pt, align=center,
                  text width=5.6em, minimum height=3.2em, inner xsep=4pt,
                  line width=0.6pt},  
    ir/.style={stage, fill=black!12, line width=0.9pt},
    arr/.style={-{Latex[length=4.5pt]}, line width=0.6pt},
    steplabel/.style={font=\scriptsize\ttfamily, inner sep=1.5pt},
    group/.style={fill=black!4, draw=black!25, rounded corners=6pt,
                  inner xsep=9pt, inner ysep=6pt},
    grouplabel/.style={font=\scriptsize\itshape, text=black!65, anchor=north west},
    node distance=1.25cm]

  \node[stage] (src) {JavaScript\\source};
  \node[stage, right=of src] (babel) {Babel AST};
  \node[stage, right=1.7cm of babel] (cpp) {C++ AST};
  \node[ir, right=of cpp] (jsir) {\sysname\\[-1pt]{\scriptsize MLIR dialects}};

  \foreach \a/\b/\fwd/\bwd in {src/babel/parse/generate, babel/cpp//,
                               cpp/jsir/lower/lift} {
    \draw[arr] ([yshift=5pt]\a.east) -- node[steplabel, above] {\fwd} ([yshift=5pt]\b.west);
    \draw[arr] ([yshift=-5pt]\b.west) -- node[steplabel, below] {\bwd} ([yshift=-5pt]\a.east);
  }
  \node[steplabel, font=\scriptsize\itshape] at ($(babel.east)!0.5!(cpp.west)+(0,13pt)$) {JSON};

  \draw[arr] ([xshift=7pt]jsir.south) .. controls +(0.3,-0.75) and +(-0.3,-0.75)
      .. ([xshift=-7pt]jsir.south) coordinate[pos=0.5] (loop);
  \node[font=\scriptsize, anchor=east, align=right] at ([xshift=-8pt]loop)
      {analyses \& transforms};
  \coordinate (bottom) at ([yshift=-3pt]loop);
  \coordinate (b1) at (src.west |- bottom);
  \coordinate (t1) at ([yshift=9pt]src.north);
  \coordinate (t2) at ([yshift=9pt]cpp.north);

  \begin{scope}[on background layer]
    \node[group, fit=(src)(babel)(b1)(t1)] (g1) {};
    \node[group, fit=(cpp)(jsir)(bottom)(t2)] (g2) {};
  \end{scope}
  \node[grouplabel] at ([shift={(3pt,-2pt)}]g1.north west) {Babel (JavaScript)};
  \node[grouplabel] at ([shift={(3pt,-2pt)}]g2.north west) {C++};
\end{tikzpicture}\end{adjustbox}
\caption{The \sysname{} pipeline. Every stage is invertible; analyses and transforms run at the IR level, and transformed IR is lifted back to source.}\label{fig:pipeline}
\end{figure}
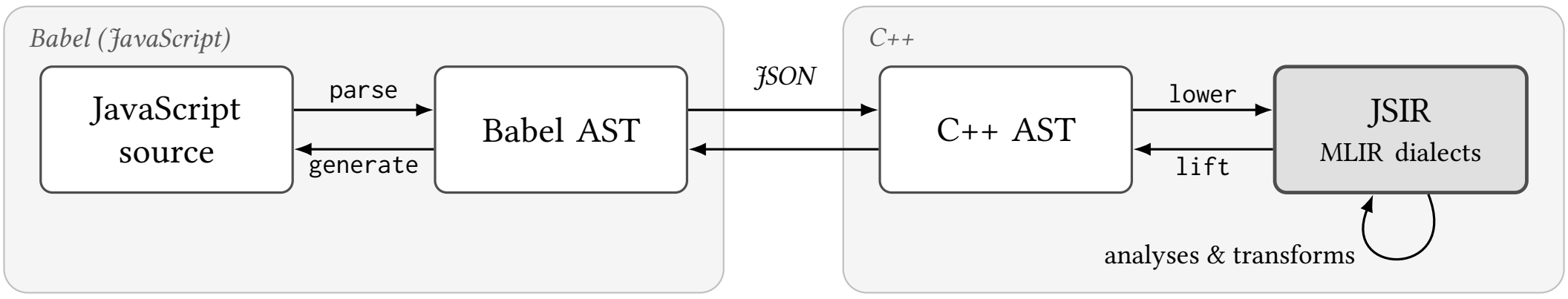

Figure~\ref{fig:pipeline} shows the pipeline.
JavaScript source is parsed to a Babel~\cite{ref:babel} AST, serialized as JSON; the JSON is deserialized into in-memory C++ AST classes; the AST is lowered to \sysname{}.
Each step is invertible: \sysname{} lifts back to the AST, which regenerates source through Babel's code generator.
Analyses and transforms run at the IR level; transformed IR is lifted back to source, yielding source-to-source transformation.
Because the AST--IR round trip is lossless (Section~\ref{sec:ir-design}), unmodified program fragments regenerate structurally identical source (Section~\ref{sec:reversibility-guarantees}), so a transformation's diff is exactly its semantic change.

All processing steps -- format conversions, AST-level transforms, IR-level transforms, and IR-level analyses -- are uniform \emph{passes} configured declaratively and composed into pipelines, e.g.~\texttt{source2ast,ast2hir,constprop,hir2ast,ast2source} runs constant propagation end-to-end from source to source.
This uniform pass architecture is what lets clients like the deobfuscation pipeline~\cite{ref:cascade} assemble task-specific tool chains without modifying \sysname{} itself.

\hypertarget{sec:ir-design}{%
\section{IR Design}\label{sec:ir-design}}

\sysname{}'s central design goal is AST ↔ IR equivalence.
In particular, the IR should preserve all information from the AST to enable source-to-source transformations: we perform dataflow analysis and transformations at the IR level, then lift the transformed IR back to source.
This section describes the key design decisions that achieve this goal.

\sysname{} comprises two MLIR dialects.
The \texttt{jsir} dialect holds operations with no internal control flow -- literals, identifiers, expressions, declarations -- which map one-to-one to AST nodes as ordinary SSA operations.
The \texttt{jshir} (\emph{high-level}) dialect holds the control-flow operations (\texttt{jshir.if\_statement}, \texttt{jshir.while\_statement}, \texttt{jshir.logical\_expression}, \ldots), each carrying its nested code as MLIR regions.

\hypertarget{sec:one-to-one}{%
\subsection{One-to-One Mapping via Post-Order Traversal}\label{sec:one-to-one}}

Each expression and statement AST node maps to one \sysname{} operation, so \sysname{} for straight-line code is a post-order traversal dump of the AST.

For example, the following block of code contains two statements:

\begin{lstlisting}[style=jsir-js]
1 + 2 + 3;
4 * 5;
\end{lstlisting}

The corresponding IR contains 10 operations (indentation added only for visual comprehension):

\begin{lstlisting}[style=jsir-ir]
      %1 = jsir.numeric_literal {1}
      %2 = jsir.numeric_literal {2}
    %12 = jsir.binary_expression {"+"} (%1, %2)
    %3 = jsir.numeric_literal {3}
  %123 = jsir.binary_expression {"+"} (%12, %3)
jsir.expression_statement (%123)
    %4 = jsir.numeric_literal {4}
    %5 = jsir.numeric_literal {5}
  %45 = jsir.binary_expression {"*"} (%4, %5)
jsir.expression_statement (%45)
\end{lstlisting}

Lifting cannot simply turn each operation into a statement -- every SSA value would become a local variable.
Instead, the lifter locates the statement-level operations in each block and recursively traverses their use-def chains to rebuild nested expression trees.
Every basic block has a statically determined ``kind'' (e.g.~a statement, a list of statements, an expression, or a list of expressions) which guides the lifting algorithm.

\hypertarget{sec:lvalues}{%
\subsection{L-Values and R-Values}\label{sec:lvalues}}

The ESTree AST represents l-values and r-values identically (both are \texttt{Identifier} nodes), but their semantics differ: an l-value is a reference to a memory location, an r-value is a value.
\sysname{} makes the distinction explicit with separate operations:

\begin{lstlisting}[style=jsir-ir]
// a = b;
%a_ref = jsir.identifier_ref {"a"}  // l-value
%b = jsir.identifier {"b"}          // r-value
%assign = jsir.assignment_expression (%a_ref, %b)
jsir.expression_statement (%assign)
\end{lstlisting}

Explicit reference operations matter for analysis precision: a dataflow analysis can treat \texttt{jsir.identifier} as a read of the variable's abstract value (lattice) while treating \texttt{jsir.identifier\_ref} as a write target, without re-deriving this distinction from context.
The same pattern extends to member expressions, which also come in value and \texttt{\_ref} variants, and to other assignable positions.

During analyses, we uniquely identify each symbol with a pair of (name, uid of its defining scope), which is resolved in a separate scope-aware symbol resolution pass.
For simplicity and alignment with ESTree, scope and symbol information is not embedded directly in the IR.
We plan to revisit this and explore the use of MLIR symbol tables (Section~\ref{sec:limitations}).

\hypertarget{sec:regions}{%
\subsection{Control Flow as Regions}\label{sec:regions}}

To preserve original control-flow structures, \sysname{} defines a dedicated operation per construct (\texttt{jshir.if\_statement}, \texttt{jshir.while\_statement}, \ldots) whose nested code is held in MLIR regions.
For example:

\begin{lstlisting}[style=jsir-ir]
// if (cond) a; else b;
%cond = jsir.identifier {"cond"}
jshir.if_statement (%cond) ({
  %a = jsir.identifier {"a"}
  jsir.expression_statement (%a)
}, {
  %b = jsir.identifier {"b"}
  jsir.expression_statement (%b)
})
\end{lstlisting}

This design preserves nesting of control flow structures, so lifting is a standard recursive traversal.

Whether a field is a region or a simple SSA value depends on whether the field has a special evaluation order.

For example, the condition of an \texttt{if-statement} is always evaluated once before the statement, so it is sufficient to represent it as an SSA operand.
The condition of a \texttt{while-statement} is evaluated on every iteration inside the loop, so it is represented with a region:

\begin{lstlisting}[style=jsir-ir]
// while (cond()) x++;
jshir.while_statement ({
  %f = jsir.identifier {"cond"}
  %c = jsir.call_expression (%f)
  jsir.expr_region_end (%c)
}, {
  %x_ref = jsir.identifier_ref {"x"}
  %u = jsir.update_expression {"++"} (%x_ref)
  jsir.expression_statement (%u)
})
\end{lstlisting}

The same principle applies to short-circuit evaluation.
In \texttt{a\ \&\&\ b}, the left operand is an SSA value (always evaluated) while the right operand is a region (conditionally evaluated):

\begin{lstlisting}[style=jsir-ir]
// x = a && b;
%x_ref = jsir.identifier_ref {"x"}
%a = jsir.identifier {"a"}
%and = jshir.logical_expression (%a) ({
  %b = jsir.identifier {"b"}
  jsir.expr_region_end (%b)
})
%assign = jsir.assignment_expression (%x_ref, %and)
jsir.expression_statement (%assign)
\end{lstlisting}

This placement rule -- \emph{SSA operand if evaluated exactly once before the construct, region if evaluated conditionally or repeatedly} -- is what makes dataflow analysis over \sysname{} possible without an explicit CFG: the analysis framework (Section~\ref{sec:dataflow}) builds a conceptual CFG by interpreting region boundaries as branch points.

\hypertarget{sec:region-taxonomy}{%
\subsection{Region Taxonomy}\label{sec:region-taxonomy}}

To guide the IR → AST lift, each region in \sysname{} is of one of four kinds: \emph{ExprRegion} (block computes one expression, terminated by \texttt{jsir.expr\_region\_end}), \emph{ExprsRegion} (a list of expressions, terminated by \texttt{jsir.exprs\_region\_end}), \emph{StmtRegion} (block holds exactly one statement-level operation), and \emph{StmtsRegion} (a list of statement-level operations).
These kinds are declared in the operation definitions and verified by the MLIR verifier, so a malformed transform fails fast instead of producing an unliftable IR.

\hypertarget{sec:early-exits}{%
\subsection{Early Exits}\label{sec:early-exits}}

Early exit operations, including \texttt{break}, \texttt{continue} (optionally labeled), \texttt{return}, and \texttt{throw}, are represented as ordinary statement operations rather than as block terminators, mirroring the AST.
We rely on the analysis framework to deduce their jump targets.
In particular, before a dataflow analysis, we recursively traverse the IR while maintaining a stack of control flow structures (loops, conditionals, labeled statements, etc.), which allows us to compute the program point that each early exit op transfers control to.
This information is added to the conceptual CFG used by the dataflow analysis.
\texttt{try}/\texttt{catch}/\texttt{finally} is handled by explicit control-flow edges among the operation's regions: control enters the protected block, flows from the block to the finalizer (or directly out when no finalizer exists), and exceptional edges route the handler into the same merge, so states from normal and exceptional paths join conservatively.

\hypertarget{sec:misfits}{%
\subsection{Nodes That Do Not Fit the Mold}\label{sec:misfits}}

Most AST nodes map to \sysname{} operations mechanically, so the AST classes, the operation definitions, and both conversion directions are generated from a single AST specification; however, 20 operations require special treatments causing them to deviate from the corresponding AST nodes.
These are all caused by practical limitations of MLIR concepts.

For example, in a \texttt{MemberAccess} operation, a static property (\texttt{b} in \texttt{a.b}) is a name which should be represented as an MLIR attribute, whereas a computed property (\texttt{b} in \texttt{a{[}b{]}}) is an evaluated expression which should be represented as an MLIR SSA value.
However, MLIR enforces that each field of an operation must either be an attribute or an SSA value.
To work around this, \texttt{MemberAccess} defines two fields for the property and exactly one is populated.
Object properties, object methods, and class members have the same static-or-computed key dichotomy.

As another example, holes in array literals and patterns (\texttt{{[}a,\ ,\ b{]}}) are represented by a \texttt{jsir.none} placeholder value, because MLIR doesn't allow null as an element in a value list.

These special cases make the AST ↔ IR conversion slightly more complicated but still manageable.

\hypertarget{sec:dataflow}{%
\section{Dataflow Analysis over Region-Based IR}\label{sec:dataflow}}

\sysname{} provides a flow-sensitive, conditional dataflow analysis API built on the MLIR dataflow framework~\cite{ref:mlir-dataflow}, with two usability improvements: a single analysis can maintain sparse (per-SSA-value) and dense (per-program-point) lattice states at the same time, whereas the builtin MLIR API requires two separate analyses; and when a state changes, the framework automatically schedules a visit of every operation that depends on that state, whereas the builtin MLIR API requires the analysis author to trigger these visits by hand.

\hypertarget{sec:analysis-model}{%
\subsection{Analysis Model}\label{sec:analysis-model}}

A dataflow analysis associates lattice states with certain IR elements called lattice anchors in MLIR.
Sparse states are attached to SSA values (e.g., ``\%1 holds the constant 3''); dense states are attached to program points, i.e.~before and after each IR operation (e.g., ``at this point, variable \texttt{a} holds the constant \texttt{"foo"}'').
An operation or a control flow edge links some lattice anchors with others.

For example, the following operation links the inputs \%0 and \%1 with the output \%2.

\begin{lstlisting}[style=jsir-ir]
%2 = jsir.binary_expression {"+"} (%0, %1)
\end{lstlisting}

A worklist algorithm traverses the IR and visits these links iteratively.
When it visits a link, it applies an analysis-specific transfer function that computes the output lattices based on the input lattices.
When the visit changes any output lattice, the algorithm triggers a new visit on any link that takes that output lattice as input.
This traversal continues until a fixpoint is reached where no lattice changes anymore~\cite{ref:kildall}.

Region-based control flow is handled by interpreting region boundaries as control-flow edges:

\begin{enumerate}
\def\labelenumi{\arabic{enumi}.}
\tightlist
\item
  \emph{Branching.} At a \texttt{jshir.if\_statement}, the state before the operation propagates into both branch regions; the states at the endpoints of the branches \emph{join} (pointwise lattice join) to form the state after the operation.
\item
  \emph{Conditionality.} Control-flow edges carry an \emph{executability} state, in the spirit of sparse conditional constant propagation~\cite{ref:sccp}.
  For example, when the condition of a branch is a known constant, we only mark one branch edge as live, and visit the corresponding branch; the other branch is therefore never visited, and its states do not pollute the join: after \texttt{if\ (true)\ ...\ else\ ...}, values from the \texttt{else} branch are simply absent.
  Dead code -- pervasive in obfuscated programs -- costs nothing and corrupts nothing.
\item
  \emph{Loops.} A while-loop's condition region is re-entered from the end of the body region, forming a cycle; the worklist iterates until the states stabilize, with standard widening guarantees inherited from the lattice design (finite height or explicit widening).
\end{enumerate}

Early-exit jump statements (\texttt{break}, \texttt{continue}, \texttt{return}, \texttt{throw}) divert state propagation to the targets computed before the analysis (Section~\ref{sec:early-exits}), so, e.g., the state after a loop joins the normal exit with every \texttt{break} site.

\hypertarget{sec:loop-example}{%
\subsection{Worked Example: Loop Fixpoint}\label{sec:loop-example}}

Consider constant propagation over:

\begin{lstlisting}[style=jsir-js]
let i = 0;
while (i < 10) { i = i + 1; }
// after the loop: i = <unknown>
\end{lstlisting}

The analysis first enters the condition region with \{i ↦ 0\}, so the condition \texttt{i\ \textless{}\ 10} evaluates to the constant \texttt{true}: only the body edge is marked executable, and the exit edge is not.

The body computes \{i ↦ 1\} and propagates back to the condition region, whose entry state becomes the join \{i ↦ 0\} ⊔ \{i ↦ 1\} = \{i ↦ ⊤\} (unknown).

The worklist re-visits the condition under this widened state; the condition is no longer a known constant, so both the body edge and the exit edge are now marked executable.
The body computes \{i ↦ ⊤\}, which does not change the join, so the fixpoint is reached with i unknown after the loop.

Had the condition been a constant \texttt{false}, the body edge would never become executable and the analysis would conclude \{i ↦ 0\} after the loop.

The re-visitation is automatic: writing a state through the framework's state references schedules every operation that reads it to be visited.

\hypertarget{sec:analysis-api}{%
\subsection{Analysis API}\label{sec:analysis-api}}

The API is a small class hierarchy parameterized by the sparse value lattice \texttt{ValueT} and the dense state lattice \texttt{StateT}.
Analyses subclass the \emph{conditional forward} analysis class, which tracks executability states on blocks and control-flow edges (Section~\ref{sec:analysis-model}), and override one transfer function over typed operations, either the generic hook below or per-operation overloads such as \texttt{VisitCallExpression}; the framework supplies operand states, the before-state, and writable references to result and after-states:

\begin{lstlisting}[style=jsir-cpp]
void VisitOp(Operation *op,
             ArrayRef<const ValueT *> operands,
             const StateT *before,
             MutableArrayRef<JsirStateRef<ValueT>> results,
             JsirStateRef<StateT> after);
\end{lstlisting}

\texttt{JsirStateRef} is the state-update utility: writing or joining through it records the change and schedules every operation that depends on the state to be visited.
An overridable predicate, \texttt{IsCfgEdgeExecutable}, decides whether each control-flow edge is executable, so an analysis can prune edges using its own facts -- constant propagation can prune a branch whose condition is resolved to false.
A further \emph{per-variable} specialization fixes the dense state to a map from scope-resolved symbols to \texttt{ValueT}, with library support for the common map-lattice operations (join, copy-on-region-entry, clobber-on-unknown-call), so a typical analysis only defines its value lattice and per-operation transfer rules.

\hypertarget{sec:constprop}{%
\subsection{Constant Propagation}\label{sec:constprop}}

Constant propagation instantiates the framework with a flat constant lattice per SSA value (sparse) and a map from symbols to constants per program point (dense), keyed by scope-resolved symbol identities so shadowed variables are tracked separately.
The corresponding transform rewrites expressions whose values are known constants and is composed with cleanup passes (Section~\ref{sec:transform-pipeline}).

\hypertarget{sec:deobfuscation}{%
\section{Application: Deobfuscation}\label{sec:deobfuscation}}

This section shows how a deobfuscator is built on \sysname{}.

Section~\ref{sec:dynamic-execution} extends constant propagation with dynamic execution, Section~\ref{sec:transform-pipeline} describes the transform passes, and Section~\ref{sec:walkthrough} shows how they compose on a real obfuscated sample.

\hypertarget{sec:dynamic-execution}{%
\subsection{Dynamic Execution During Constant Propagation}\label{sec:dynamic-execution}}

Static constant propagation alone cannot defeat real obfuscation, which routes values through decoder functions:

\begin{lstlisting}[style=jsir-js]
let a = "SGVsbG8gd29ybGQh";
let b = atob;
let c = b(a);   // c = "Hello world!"
\end{lstlisting}

Before the analysis starts, we load a piece of JavaScript code, called the \emph{prelude}, into an embedded QuickJS~\cite{ref:quickjs} engine.
During constant propagation, when the analysis visits a call to a \emph{built-in} function and every argument is a known constant, it evaluates the call and uses the result as the call's abstract value.
The built-in functions are functions that the prelude defines, which run in QuickJS, and a small set of common decoders that we implement natively, such as \texttt{atob}.
In the example above, the analysis resolves \texttt{b} to \texttt{atob} through the alias, evaluates \texttt{atob("SGVsbG8gd29ybGQh")}, and propagates the decoded string \texttt{"Hello\ world!"} -- which the transform then inlines into the source.

This design has three properties worth noting.
First, it is \emph{flow-sensitive}: execution happens at the analysis's program point, so aliasing (\texttt{let\ b\ =\ atob}) and scope shadowing are resolved by the dataflow analysis, not by syntactic pattern matching.
Second, it is \emph{sandboxed}: prelude functions execute inside the embedded engine with no ambient authority, even when the prelude comes from a malicious sample.
Third, it is \emph{selective}: only calls to built-in functions are executed; the rest of the program is analyzed purely statically, so the technique does not inherit dynamic analysis's coverage problem.

\paragraph{Prelude extraction}

Obfuscators often insert custom decoder functions and route constants through them throughout the obfuscated code.
To deobfuscate such code, we find these decoders and extract them into the prelude, so that constant propagation treats them as built-in functions.

The deobfuscator supports two ways to designate the decoders: automatic detection by an LLM, which names the decoder statements by their top-level index~\cite{ref:cascade}, and \texttt{//\ exec:begin} / \texttt{//\ exec:end} comment markers, which \sysname{}'s own test suite uses.
A dedicated AST transform, run before lowering, removes the designated statements from the AST, returns their source text, and records the UID of the original global scope, so that identifiers in the remaining program still resolve to the prelude's symbols even though their definitions are gone.
The prelude source is regenerated in Babel's \emph{compact} mode (Section~\ref{sec:walkthrough} shows why this matters) and evaluated once in a fresh engine runtime; the global functions it defines become the callable set.
Because the engine persists across the fixpoint computation, a prelude may legitimately hold mutable state -- the shuffled string array of a commodity obfuscator is exactly such state -- and every concrete call observes the state left by the prelude's own initialization code.
Concrete evaluation is attempted only when the callee resolves to a built-in function and every argument is a known constant; any engine exception leaves the call's value unknown.

\paragraph{Inline bindings}

The basic constant propagation of Section~\ref{sec:constprop} is intra-procedural: it does not see through function calls or object properties.
To go beyond it, the analysis inlines simple functions, objects, and variables: functions whose body is a single \texttt{return}, object literals of such functions, and variables that are assigned once and never mutated.
For example, \texttt{wrapper(f,\ x)} with \texttt{wrapper\ =\ (a,\ b)\ =\textgreater{}\ a(b)} collapses to a direct call of the decoder \texttt{f}, which the engine then evaluates.

\hypertarget{sec:transform-pipeline}{%
\subsection{The Transform Pipeline}\label{sec:transform-pipeline}}

Transforms are MLIR passes over \sysname{}, composed into task-specific pipelines.
The deobfuscation-oriented transforms include constant propagation (with or without dynamic execution), dead code elimination, and a set of normalization passes that undo common obfuscation idioms: splitting sequence (comma) expressions into statements, splitting multi-declarator declarations, peeling redundant parentheses, normalizing computed object properties (\texttt{obj{[}"x"{]}} to \texttt{obj.x}), hoisting named functions, and removing injected directives.
Two passes operate on the AST rather than the IR, because they need the original source text: prelude extraction (above) and comment erasure.
Each pass is small because the IR does the heavy lifting: e.g., dead code elimination reuses the conditional analysis's executability facts to replace an \texttt{if} whose condition is constant by the live branch, delete loops whose condition is constantly false, and remove function declarations that are never referenced, then lifts the result back to source.

\hypertarget{sec:walkthrough}{%
\subsection{Walkthrough}\label{sec:walkthrough}}

We walk through how \sysname{}'s pieces compose against real output of a widely used commodity obfuscator~\cite{ref:javascript-obfuscator}, taken from \sysname{}'s test suite.
The original program is one line:

\begin{lstlisting}[style=jsir-js]
console.log("Hello World!");
\end{lstlisting}

The obfuscated version (abridged; the full sample is ∼70 lines) employs four cooperating layers:

\begin{lstlisting}[style=jsir-js]
// (1) Decoder: index -> string, and an alias of it.
function _0xc139(_0x3192ba, _0x74ebe0) {
  var _0x580c2e = _0x525e();
  return _0xc139 = function(_0x328044, _0x59e9bd) {
    _0x328044 = _0x328044 - 0x1ce;
    var _0x525e12 = _0x580c2e[_0x328044];
    return _0x525e12;
  }, _0xc139(_0x3192ba, _0x74ebe0);
}
var _0x4cdc8a = _0xc139;
// (2) Rotation: shuffle the array until a checksum matches.
(function(_0xd6f5c4, _0x371e8a) {
  var _0x23cd2a = _0xc139, _0xdfbb38 = _0xd6f5c4();
  while (!![]) {
    try {
      var _0xea482b =
          parseInt(_0x23cd2a(0x1d8)) / 0x1 * /* ... */;
      if (_0xea482b === _0x371e8a) break;
      else _0xdfbb38['push'](_0xdfbb38['shift']());
    } catch (_0x4b4c62) {
      _0xdfbb38['push'](_0xdfbb38['shift']());
    }
  }
}(_0x525e, 0x4b1cb));
// (3) String array.
function _0x525e() {
  var _0x305233 = ['1526247KRXxzR', '20DaDeWd',
      /* ... */ 'toString', 'log', '4808LchUoV', /* ... */];
  _0x525e = function() { return _0x305233; };
  return _0x525e();
}
// (4) Self-defending wrapper (anti-tampering).
var _0x59e9bd = (function() { /* ... */ }());
var _0x328044 = _0x59e9bd(this, function() {
  var _0x1be07d = _0xc139;
  return _0x328044[_0x1be07d(0x1d4)]()[_0x1be07d(0x1d2)](
      /* ... */)[_0x1be07d(0x1d2)]('(((.+)+)+)+$');
});
_0x328044();
// Payload:
console[_0x4cdc8a(0x1d5)]('Hello\x20World!');
\end{lstlisting}

The property name \texttt{log} in the payload is replaced by a call to the decoder \texttt{\_0xc139} (through the alias \texttt{\_0x4cdc8a}), which indexes a string array that is only correct \emph{after} the rotation IIFE has shuffled it to satisfy a numeric checksum.
No syntactic pattern reveals that \texttt{\_0x4cdc8a(0x1d5)} is \texttt{"log"}: recovering it requires actually running the decoder infrastructure.

The pipeline proceeds as follows.
Layers (1)--(4) are designated as the \emph{prelude} (Section~\ref{sec:dynamic-execution}).
The prelude-extraction transform removes these statements from the AST and loads their source into the embedded engine, executing the rotation loop concretely so the string array reaches its decoded order.
Because the prelude defines \texttt{\_0x4cdc8a}, constant propagation treats it as a built-in function: it evaluates the call \texttt{\_0x4cdc8a(0x1d5)} in the engine and obtains the string \texttt{"log"}.
The analysis also lists every computed constant with its source range (here: \texttt{\_0x4cdc8a(0x1d5)\ ↦\ "log"}), which a downstream tool (or an analyst) can use when the transform is not applied wholesale.
The transform rewrites the call to a literal, the extracted decoder machinery is already gone from the program, and the result lifts back to source as:

\begin{lstlisting}[style=jsir-js]
console["log"]("Hello World!");
\end{lstlisting}

The property-normalization pass (Section~\ref{sec:transform-pipeline}) then rewrites \texttt{console{[}"log"{]}} to \texttt{console.log}, which gives exactly the original program.
Because the AST--IR round trip is lossless (Section~\ref{sec:ir-design}), code that the transforms do not touch lifts back with its original structure, so the only differences between the input and the output are the removed prelude and the recovered constant, up to formatting and literal spelling (Section~\ref{sec:reversibility-guarantees}).

Two adversarial details are worth noting.
First, the \emph{self-defending} layer (4) re-serializes its own function with \texttt{toString()} and searches it with the regular expression \texttt{(((.+)+)+)+\$} -- a catastrophic-backtracking bomb that hangs if the code has been pretty-printed, a deliberate anti-tampering trap.
\sysname{} sidesteps it by re-generating the prelude in \emph{compact} mode before execution, so the regex matches in linear time.
Second, the rotation loop's checksum (2) means a syntactic deobfuscator that merely inlines the string array \emph{in source order} produces wrong strings; correctness requires executing the rotation, which the prelude design provides for free.
Both defenses defeat pattern-based tools but are absorbed by the hybrid static--dynamic design.
Section~\ref{sec:eval-analysis} evaluates this pipeline on 1,000 obfuscated programs, including the self-defending preset of the same obfuscator.

\hypertarget{sec:hermes}{%
\section{Application: Decompiling Hermes Bytecode}\label{sec:hermes}}

Hermes~\cite{ref:hermes} is a custom JavaScript bytecode optimized for React Native applications.
It is a \emph{non-SSA, register-based} bytecode, representing the program as a flat list of functions, each with a numeric ID.
Control flow is represented by \emph{branch} statements that act as relative jumps, and \emph{call} statements that reference \emph{closures}, which pair an environment with a function ID.
Variables are represented as loads/stores against registers, and JavaScript objects have dedicated Get/Put/Del instructions to handle properties.
In summary, it is a bytecode that combines low-level constructs (registers, branches) with high-level semantics (objects, closures), making \sysname{} an ideal candidate as a middleware when lifting to JavaScript source.

We walk through the compilation/decompilation round-trip for a simple function.
The original program is as follows:

\begin{lstlisting}[style=jsir-js]
var x = 3;
var y = 5;
var z = x + y;
if (z > 7) {
  print('foo');
}
print('bar');
\end{lstlisting}

When compiled and dumped with \texttt{hbcdump} (the official Hermes parser; see~\cite{ref:hermes}), we can inspect the low-level bytecode (with irrelevant instructions abridged):

\begin{lstlisting}[style=jsir-plain]
Function<global>0(1 params, 22 registers, 0 symbols):
Offset in debug table: source 0x0000, lexical 0x0000
...
// Literals (constants / strings) written to registers
[@ 19] LoadConstUInt8 1<Reg8>, 3<UInt8>
[@ 24] LoadConstUInt8 3<Reg8>, 5<UInt8>
[@ 27] LoadConstUInt8 4<Reg8>, 7<UInt8>
[@ 30] LoadConstString 5<Reg8>, 1<UInt16>  // string_table[1] = "bar"
[@ 34] LoadConstString 6<Reg8>, 0<UInt16>  // string_table[0] = "foo"
...
// Unary and binary operators act on registers
[@ 63] Add 10<Reg8>, 8<Reg8>, 9<Reg8>
...
// Conditionals are boolean operators (e.g. comparisons) and Jmp operations
[@ 78] Greater 12<Reg8>, 11<Reg8>, 4<Reg8>
[@ 82] JmpTrue 5<Addr8>, 12<Reg8>
[@ 85] Jmp 21<Addr8>
...
// Function calls are executed via Call operations
[@ 99] Call 3<Reg8>, 1<Reg8>, 2<UInt8>     // print('foo')
...
[@ 118] Call 3<Reg8>, 1<Reg8>, 2<UInt8>    // print('bar')
...
\end{lstlisting}

\begin{figure}[t]\centering
\begin{adjustbox}{max width=\linewidth}\begin{tikzpicture}[
    stage/.style={draw=black!70, fill=white, rounded corners=3pt, align=center,
                  font=\footnotesize, text width=5.4em, minimum height=2.9em,
                  inner xsep=3pt, line width=0.6pt},  
    ir/.style={stage, fill=black!12, line width=0.9pt},
    arr/.style={-{Latex[length=4pt]}, line width=0.6pt},
    steplabel/.style={font=\scriptsize, align=center, text width=6.2em,
                      anchor=north, inner sep=1pt},
    group/.style={fill=black!4, draw=black!25, rounded corners=6pt,
                  inner xsep=4pt, inner ysep=4pt},
    grouplabel/.style={font=\scriptsize\itshape, text=black!65, anchor=north west},
    node distance=0.5cm]

  \node[stage] (bc) {Hermes\\Bytecode};
  \node[stage, right=of bc] (lir) {HermesLIR};
  \node[stage, right=of lir] (mir) {HermesMIR};
  \node[stage, right=of mir] (ssa) {HermesSSAIR};
  \node[ir, right=of ssa] (jsir) {\sysname};
  \node[stage, right=of jsir] (js) {JS};

  \coordinate (gtop) at ([yshift=10pt]lir.north);
  \begin{scope}[on background layer]
    \node[group, fit=(lir)(mir)(ssa)(gtop)] (g) {};
  \end{scope}
  \node[grouplabel] at ([shift={(2pt,-1.5pt)}]g.north west) {Hermes IRs};

  \foreach \a/\b/\why in {
      bc/lir/{One-to-one\\transformation},
      lir/mir/{Split into\\basic blocks},
      mir/ssa/{Lift to SSA\\(Mem2Reg)},
      ssa/jsir/{CFG lift,\\pattern-based\\lifting to \sysname},
      jsir/js/{Emit\\JavaScript}} {
    \draw[arr] (\a) -- (\b);
    \node[steplabel] at ($(\a.east)!0.5!(\b.west) - (0, 1.75em) - (0, 6pt)$) {\why};
  }
\end{tikzpicture}\end{adjustbox}
\caption{The high-level design of the Hermes decompiler.}\label{fig:hermes-design}
\end{figure}
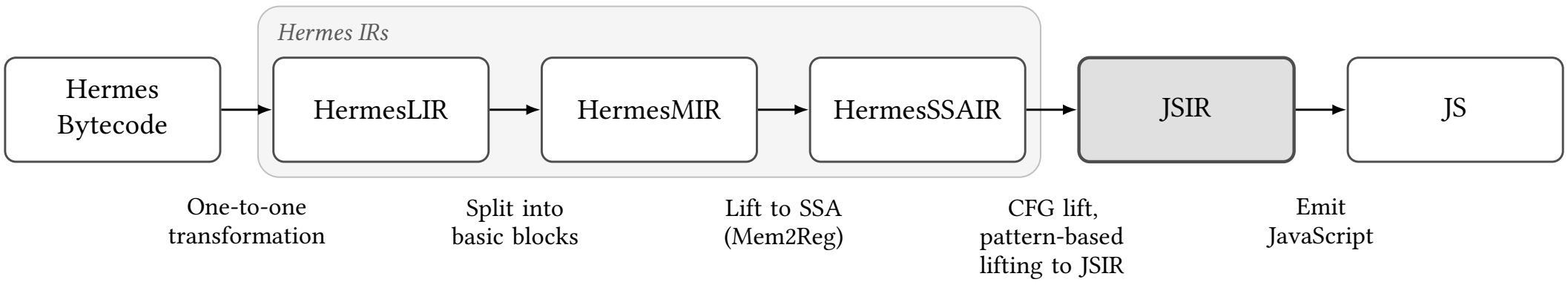

Our high-level strategy for lifting this to JS is as follows.
First, we parse the raw-binary bytecode file to convert it to a custom low-level MLIR dialect called \texttt{hermeslir}, which is a one-to-one representation of the bytecode instructions.
Then, we find all basic block boundaries with a linear scan over all \texttt{Jmp} instructions, emitting a CFG in a mid-level custom dialect called \texttt{hermesmir}.
We use MLIR's \texttt{mem2reg} pass to convert the register-based IR into an SSA dialect (\texttt{hermesssair}).
Finally, we use a custom CFG-lifting algorithm to raise the basic block graphs into high-level \texttt{if}/\texttt{while} \sysname{} instructions, and other patterns to lift entirely to \sysname{}.
We then use \sysname{}'s IR-to-source transformation to raise back to JavaScript.
Figure~\ref{fig:hermes-design} shows this design.

The result, shown below, closely resembles the semantics of the original program and is suitable for analysis.

\begin{lstlisting}[style=jsir-js]
function func0_global(p0) {
  global.x = 3;
  global.y = 5;
  global.z = x + y;
  if (z > 7) {
    print(undefined, "foo");
  } else {}
  return print(undefined, "bar");
}
\end{lstlisting}

\hypertarget{sec:evaluation}{%
\section{Evaluation}\label{sec:evaluation}}

We evaluate \sysname{} on four research questions:

\begin{itemize}
\tightlist
\item
  \textbf{RQ1 (Fidelity)} What fraction of real-world JavaScript survives the source → AST → IR → AST → source round trip with semantically and structurally identical output?
\item
  \textbf{RQ2 (Analysis capability)} How effective is constant propagation with dynamic execution at recovering obscured values from obfuscated code compared to static constant propagation and rule-based deobfuscation, and how robustly does it handle adversarial inputs?
\item
  \textbf{RQ3 (Performance)} What are the per-stage costs of parsing, lowering, analysis, and lifting, how do they scale with input size, and how do they compare against existing JavaScript tools?
\item
  \textbf{RQ4 (Deployment)} Does the IR design hold up across distinct production workloads?
\end{itemize}

\hypertarget{sec:eval-roundtrip}{%
\subsection{Round-Trip Fidelity (RQ1)}\label{sec:eval-roundtrip}}

We evaluate \texttt{-\/-passes=source2ast,ast2hir,hir2ast,ast2source} across five corpora totaling 37,314 JavaScript files (756.1 MB): (a) \textbf{Top sites}, 1,703 production scripts and bundles (169.1 MB) collected from the publicly served pages of the Tranco top-250 web domains; (b) \textbf{npm packages}, 32,686 non-test \texttt{.js}/\texttt{.mjs}/\texttt{.cjs} source and bundle files (561.4 MB) drawn from widely depended-on npm packages (excluding \texttt{test/} and \texttt{fixtures/} directories that intentionally embed malformed syntax); (c) \textbf{Obfuscated}, 1,000 programs (3.6 MB) generated by obfuscating 250 runnable Test262 programs under four \texttt{javascript-obfuscator}~\cite{ref:javascript-obfuscator} configurations (Section~\ref{sec:eval-analysis}); and two reference suites, (d) \textbf{Test262} (592 executable language-conformance tests, 0.5 MB) and (e) \textbf{Closure Library} (1,333 modules, 21.5 MB).

Following Section~\ref{sec:reversibility-guarantees}, we distinguish three levels of equivalence on parsed inputs: \emph{byte-identical} (exact byte match on emitted text), \emph{AST-identical} (the lifted in-memory AST matches the original parsed AST structurally across all node types, operators, flags, and literals, modulo source coordinates), and \emph{source-identical} (re-parsing the regenerated source yields an AST identical to the original).
For executable corpora (\texttt{Obfuscated} and \texttt{Test262}), we additionally execute every round-tripped file against its runtime assertion harness.

\begin{table}[t]
\caption{AST ↔ IR round-trip fidelity across 37,314 files (756.1 MB). Percentages for fidelity columns are over parsed files. \label{tab:roundtrip}}
\footnotesize
\begin{adjustbox}{max width=\linewidth}
\begin{tabular}{@{}lrrrrrrr@{}}
\toprule
\textbf{Corpus} & \textbf{Files} & \textbf{MB} & \textbf{Parsed} & \textbf{AST-identical} & \textbf{Source-identical} & \textbf{Byte-identical} & \textbf{IR Failures} \\
\midrule
Top sites & 1,703 & 169.1 & 1,703 (100.0\%) & 1,703 (100.0\%) & 1,703 (100.0\%) & 22 (1.29\%) & 0 (0.00\%) \\
npm packages & 32,686 & 561.4 & 32,300 (98.82\%) & 32,298 (99.99\%) & 32,298 (99.99\%) & 3,842 (11.89\%) & 2 (0.01\%) \\
Obfuscated & 1,000 & 3.6 & 1,000 (100.0\%) & 1,000 (100.0\%) & 1,000 (100.0\%) & 0 (0.00\%) & 0 (0.00\%) \\
Test262 & 592 & 0.5 & 592 (100.0\%) & 592 (100.0\%) & 592 (100.0\%) & 45 (7.60\%) & 0 (0.00\%) \\
Closure Library & 1,333 & 21.5 & 1,333 (100.0\%) & 1,333 (100.0\%) & 1,333 (100.0\%) & 21 (1.58\%) & 0 (0.00\%) \\
\textbf{Total} & \textbf{37,314} & \textbf{756.1} & \textbf{36,928 (98.97\%)} & \textbf{36,926 (99.99\%)} & \textbf{36,926 (99.99\%)} & \textbf{3,930 (10.64\%)} & \textbf{2 (0.01\%)} \\
\bottomrule
\end{tabular}
\end{adjustbox}
\end{table}

Table~\ref{tab:roundtrip} shows the results.
Across all 36,928 files parsed by Babel's plain-JavaScript configuration, \textbf{99.99\% (36,926)} round-trip with an identical AST and \textbf{99.99\% (36,926)} regenerate source that re-parses to an identical AST.
On all 1,000 obfuscated programs and 592 Test262 programs, \textbf{100\% pass their runtime Test262 test assertions} after round-tripping.
Byte-identical rates are low (0--11.9\%) by design: Babel pretty-prints canonical whitespace and indentation (Section~\ref{sec:reversibility-guarantees}), whereas web bundles and obfuscator outputs are minified onto single lines.

\paragraph{Failure taxonomy}

The non-round-tripped files fall into two categories: (a) parser configuration boundaries (386 files in npm, 1.18\%) --- TypeScript/Flow annotations, JSX, or import attributes not enabled in \sysname{}'s plain‑JS Babel configuration, which fail in source2ast before reaching \sysname{}; and (b) transport limit (1 file, 0.003\%) --- a 21.6 MB bundle whose serialized AST exceeds the embedded engine's maximum string length.
No parsed file fails in ast2hir, hir2ast, or the MLIR verifier.

\hypertarget{sec:eval-analysis}{%
\subsection{Analysis Capability (RQ2)}\label{sec:eval-analysis}}

\paragraph{Methodology}

Because commodity obfuscators themselves harbor semantics-breaking bugs~\cite{ref:obsmith}, we validate ground-truth semantics \emph{before} evaluating recovery.
We select 250 diverse, self-contained Test262 programs (each containing at least five string literals or static API/property accesses, totaling 2,493 payload constants per configuration: 348 string literals and 2,145 property/API names) and obfuscate each with \texttt{javascript-obfuscator} v4.0.2~\cite{ref:javascript-obfuscator} under four escalating presets:

\begin{itemize}
\tightlist
\item
  \textbf{String Array (\texttt{SA}):} extracts literals and property names into a global table queried through an index-shifted decoder (\texttt{a.b} becomes \texttt{a{[}\_0x1a2b(0x10){]}}).
\item
  \textbf{Rotated + Wrappers (\texttt{Rot}):} Base64-encodes and shuffles the table, prepends a checksum-verified rotation IIFE, and wraps decoder calls in chained function/variable aliases.
\item
  \textbf{Control-Flow Flattening (\texttt{CFF}):} adds \texttt{switch}-dispatch state machines, dead-code injection, and 5-character string-chunk splitting on top of \texttt{Rot}.
\item
  \textbf{Self-Defending (\texttt{SD}):} switches string encoding to RC4, retains rotation, CFF, and chunk splitting, and injects anti-formatting \texttt{toString().search("(((.+)+)+)+\$")} traps.
\end{itemize}

Executing all 1,000 obfuscated files under the Test262 harness confirms that \textbf{1,000 / 1,000 (100.0\%)} preserve runtime behavior prior to deobfuscation.
Across the four presets, obfuscation hides 94.17\% of original payload constants (9,391 of 9,972; only 581 survive unobfuscated in the AST).

We compare three pipelines: (1) \textbf{\sysname{} Static ConstProp}, (2) \textbf{\sysname{} ConstProp + Exec} (prelude identification of the top-level string-array, rotation, and decoder statements as in Section~\ref{sec:dynamic-execution}, followed by constant propagation with dynamic execution and property/concatenation folding), and (3) \textbf{Restringer} v2.3.0~\cite{ref:restringer}, a widely used open-source rule-based JavaScript deobfuscator, with an 18 s per-sample timeout.
We measure completion rate, recall over \emph{obscured} constants (and over \emph{all} original constants), and post-deobfuscation Test262 pass rate.

\begin{table}[t]
\caption{Constant recovery and runtime semantic preservation across 1,000 semantics-verified obfuscated Test262 programs (9,972 constants total; 9,391 obscured). \label{tab:deobfuscation}}
\footnotesize
\begin{adjustbox}{max width=\linewidth}
\begin{tabular}{@{}llrrrrr@{}}
\toprule
\textbf{Config} & \textbf{Tool} & \textbf{Completed} & \textbf{Obscured Rec.} & \textbf{Total Recall} & \textbf{Test262 (Pretty / Compact)} & \textbf{Mean Time} \\
\midrule
\texttt{SA} (250) & Static ConstProp & 250 (100.0\%) & 0.00\% & 5.90\% & 81.2\% / 81.2\% & 0.46 s \\
& Restringer~\cite{ref:restringer} & 250 (100.0\%) & 92.97\% & 93.38\% & 64.8\% / 64.8\% & 1.56 s \\
& \textbf{ConstProp + Exec} & \textbf{248 (99.2\%)} & \textbf{98.85\%} & \textbf{98.52\%} & \textbf{80.4\% / 80.4\%} & \textbf{0.92 s} \\
\texttt{Rot} (250) & Static ConstProp & 250 (100.0\%) & 0.13\% & 5.90\% & 81.2\% / 81.2\% & 0.49 s \\
& Restringer~\cite{ref:restringer} & 185 (74.0\%) & 61.56\% & 62.74\% & 45.2\% / 45.2\% & 11.05 s \\
& \textbf{ConstProp + Exec} & \textbf{248 (99.2\%)} & \textbf{98.85\%} & \textbf{98.52\%} & \textbf{80.4\% / 80.4\%} & \textbf{0.98 s} \\
\texttt{CFF} (250) & Static ConstProp & 250 (100.0\%) & 0.17\% & 5.90\% & 81.2\% / 81.2\% & 0.50 s \\
& Restringer~\cite{ref:restringer} & 102 (40.8\%) & 35.45\% & 36.42\% & 31.6\% / 31.6\% & 14.06 s \\
& \textbf{ConstProp + Exec} & \textbf{248 (99.2\%)} & \textbf{98.85\%} & \textbf{98.52\%} & \textbf{80.4\% / 80.4\%} & \textbf{1.00 s} \\
\texttt{SD} (250) & Static ConstProp & 250 (100.0\%) & 0.00\% & 5.90\% & 0.0\% / 81.2\% & 0.54 s \\
& Restringer~\cite{ref:restringer} & 0 (0.0\%) & 0.00\% & 0.00\% & 0.0\% / 0.0\% & 18.07 s \\
& \textbf{ConstProp + Exec} & \textbf{249 (99.6\%)} & \textbf{99.49\%} & \textbf{99.32\%} & \textbf{8.0\% / 80.8\%} & \textbf{1.12 s} \\
\textbf{All (1,000)} & Static ConstProp & 1,000 (100.0\%) & 0.07\% & 5.90\% & 60.9\% / 81.2\% & 0.50 s \\
& Restringer~\cite{ref:restringer} & 537 (53.7\%) & 47.49\% & 48.13\% & 35.4\% / 35.4\% & 11.19 s \\
& \textbf{ConstProp + Exec} & \textbf{993 (99.3\%)} & \textbf{99.01\%} & \textbf{98.72\%} & \textbf{62.3\% / 80.5\%} & \textbf{1.00 s} \\
\bottomrule
\end{tabular}
\end{adjustbox}
\end{table}

\paragraph{Constant recovery}

Table~\ref{tab:deobfuscation} highlights three findings.
First, purely static constant propagation recovers \textbf{0.07\%} of obscured constants (7 of 9,391): because every lookup indexes a runtime-mutated array through a stateful decoder, static folding sees only opaque calls.
Second, rule-based deobfuscation degrades sharply as obfuscation layers compose: Restringer recovers 92.97\% of obscured constants on plain \texttt{SA}, drops to 61.56\% on \texttt{Rot} (65 timeouts) and 35.45\% on \texttt{CFF} (148 timeouts), and collapses to \textbf{0.00\%} on \texttt{SD} (250 / 250 timeouts), where formatting inside its normalization passes triggers the catastrophic-backtracking regex trap.
Third, \sysname{}'s constant propagation with dynamic execution is invariant to obfuscation complexity, completing on \textbf{99.3\%} of samples with \textbf{zero timeouts} (1.00 s mean CLI time, 11.2× faster than Restringer) and recovering \textbf{99.01\%} of all obscured constants (\textbf{99.39\%} of obscured API/property names and \textbf{95.34\%} of obscured string literals), peaking at \textbf{99.49\%} on \texttt{SD}.

\paragraph{Semantic preservation insights}

Executing the deobfuscated outputs against Test262 exposes two practical subtleties.
First, under \texttt{SD}, pretty-printing the lifted output causes 229 of 250 runs to hang at test time (8.0\% pass), even though constant propagation with dynamic execution already recovered 99.49\% of constants---because \texttt{javascript-obfuscator} injects a \emph{second} \texttt{selfDefending} guard inside the payload itself.
Emitting the lifted AST in Babel's \texttt{compact} mode eliminates the formatting change and restores Test262 pass rates from \textbf{8.0\% to 80.8\%}, matching the non-\texttt{SD} presets (80.4\%).
Second, while pure IR round-tripping is 100\% semantics-preserving (Section~\ref{sec:eval-roundtrip}), aggressive whole-program constant rewriting fails assertions on 18.8\% of Test262 programs that mutate outer-scope \texttt{let}/\texttt{var} counters lazily inside nested closures (e.g., \texttt{let\ calls\ =\ 0;\ iter.filter(x\ =\textgreater{}\ (++calls,\ x))}), because intra-procedural dense states do not yet track cross-closure writes.
Scoping rewrites solely to prelude-rooted symbols---as done in CASCADE~\cite{ref:cascade}---avoids rewriting user variables altogether.

\paragraph{Adversarial robustness}

To stress-test sandbox containment (Section~\ref{sec:soundness}), we construct 24 hostile preludes across six attack classes (four variants each): infinite loops (\texttt{while(true)}, corrupted rotation checksums), catastrophic-backtracking \texttt{selfDefending} regex bombs, heap/string exhaustion (\texttt{s\ +=\ s}, \texttt{repeat} bombs, nested array cloning), infinite recursion (direct, mutual, getter, and \texttt{toString} cycles), runtime exception traps (explicit \texttt{throw}, \texttt{Proxy} traps, malformed \texttt{decodeURIComponent}), and sandbox-escape probes (\texttt{require(\textquotesingle{}fs\textquotesingle{})}, \texttt{process.env}, \texttt{fetch}, QuickJS \texttt{os}/\texttt{std} globals).
Across all \textbf{24 / 24} inputs, \sysname{} records \textbf{zero crashes and zero sandbox escapes}: 18 / 24 complete normally in 397--537 ms by catching engine stack/string/exception failures and conservatively widening the failed call to ⊤ (including \textbf{4 / 4} regex-bomb preludes where Restringer times out on all four, and \textbf{4 / 4} throwing preludes where sibling valid decoder calls in the same statement are still recovered), while the remaining 6 / 24 non-terminating CPU/allocation loops terminate cleanly under a 3 s wall-clock budget.

\hypertarget{sec:eval-performance}{%
\subsection{Performance (RQ3)}\label{sec:eval-performance}}

We evaluate both \emph{where} time is spent across stages and how \sysname{}'s C++ IR layer compares against standard JavaScript toolchains.

\paragraph{Per-stage breakdown and scaling}

We instrument microsecond timers around all six round-trip stages across 34,908 successfully round-tripped files (653.3 MB across \texttt{Top\ sites}, \texttt{npm}, and \texttt{Obfuscated}).
Table~\ref{tab:stage-runtime} reports each stage's share of total CPU time and effective single-core throughput.

\begin{table}[t]
\caption{Per-stage runtime share and single-core throughput across 34,908 files (653.3 MB). \label{tab:stage-runtime}}
\footnotesize
\begin{adjustbox}{max width=\linewidth}
\begin{tabular}{@{}llrrr@{}}
\toprule
\textbf{Stage} & \textbf{Runtime} & \textbf{Share (\%)} & \textbf{Throughput (MB/s)} & \textbf{Median (\texttt{1–10\ KB} / \texttt{10–100\ KB})} \\
\midrule
1. \texttt{parse} (\texttt{source2ast} + scopes + JSON) & QuickJS (Babel) & 68.70\% & 0.08 & 10.6 ms / 172.9 ms \\
2. \texttt{decode} (JSON → C++ AST) & Native C++ & 5.28\% & 1.01 & 0.88 ms / 13.5 ms \\
3. \texttt{lower} (\texttt{ast2hir}) & Native C++ (MLIR) & 3.37\% & 1.58 & 0.55 ms / 7.38 ms \\
4. \texttt{lift} (\texttt{hir2ast}) & Native C++ (MLIR) & 0.47\% & 11.28 & 0.12 ms / 1.31 ms \\
5. \texttt{encode} (C++ AST → JSON) & Native C++ & 1.59\% & 3.34 & 0.30 ms / 4.21 ms \\
6. \texttt{generate} (JSON + \texttt{ast2source}) & QuickJS (Babel) & 20.58\% & 0.26 & 3.55 ms / 48.9 ms \\
\textbf{C++ IR + AST total (Stages 2--5)} & \textbf{Native C++} & \textbf{10.72\%} & \textbf{0.50} & \textbf{1.86 ms / 26.5 ms} \\
\textbf{Pure MLIR \texttt{lower\ +\ lift} (Stages 3--4)} & \textbf{Native C++ (MLIR)} & \textbf{3.84\%} & \textbf{1.39} & \textbf{0.68 ms / 8.69 ms} \\
\textbf{End-to-end round-trip (Stages 1--6)} & \textbf{Self-contained binary} & \textbf{100.00\%} & \textbf{0.053} & \textbf{16.3 ms / 253.0 ms} \\
\bottomrule
\end{tabular}
\end{adjustbox}
\end{table}

Nearly \textbf{89.3\%} of end-to-end time is spent inside the embedded QuickJS engine running Babel's JavaScript parser, lexical scope analyzer, JSON serializer, and code generator (\texttt{parse} 68.7\% + \texttt{generate} 20.6\%).
All native C++ stages combined account for \textbf{10.7\%} of runtime (0.50 MB/s), and the core MLIR \texttt{ast2hir} lowering (1.58 MB/s) plus \texttt{hir2ast} lifting (11.28 MB/s) account for just \textbf{3.84\%} (1.39 MB/s combined).
Across the corpus, overall median per-file latency is \textbf{20.5 ms} (\texttt{p90} = 237.8 ms).
Fitting log-log ordinary least squares across all 32,983 files ≥ 1 KB confirms near-linear scaling in the IR conversions: \texttt{lift} scales with exponent \emph{α} = 1.15 (\emph{R}² = 0.82), \texttt{lower} with \emph{α} = 1.29 (\emph{R}² = 0.82), and end-to-end runtime with \emph{α} = 1.35 (\emph{R}² = 0.83), where the modest superlinearity stems from Babel scope-table traversal on multi-megabyte minified web bundles.

\paragraph{Baseline comparison}

To isolate the cost of QuickJS sandboxing and scope/JSON serialization, we benchmark an unloaded single core across a stratified sample of 215 files (17.55 MB, spanning \texttt{\textless{}1\ KB} to \texttt{2.5\ MB} across all corpora) against (1) \textbf{Babel in Node.js} (V8 JIT, \texttt{parse\ +\ generate} only), (2) \textbf{\sysname{}'s Babel bridge in Node.js} (running \sysname{}'s exact \texttt{babel-traverse} scope-table extraction and JSON AST serialization on V8 JIT), and (3) \textbf{Closure Compiler}~\cite{ref:closure-compiler} (\texttt{SIMPLE\_OPTIMIZATIONS} on a warm OpenJDK 26 JVM).
We also measure \sysname{}'s fixpoint constant propagation and an embedded-V8 C++ build on the ≥ 50 KB subset (5.78 MB).

\begin{table}[t]
\caption{Unloaded single-core throughput and latency on the 215-file stratified benchmark (17.55 MB). \label{tab:baselines}}
\footnotesize
\begin{adjustbox}{max width=\linewidth}
\begin{tabular}{@{}lrrrr@{}}
\toprule
\textbf{System / Stage Configuration} & \textbf{Succeeded} & \textbf{Throughput (MB/s)} & \textbf{Median (\texttt{p50})} & \textbf{\texttt{p90}} \\
\midrule
Babel 7 in Node.js (V8 JIT, \texttt{parse\ +\ generate} only) & 215 / 215 & 4.94 & 1.27 ms & 37.6 ms \\
Closure Compiler (\texttt{SIMPLE\_OPTIMIZATIONS}, warm JVM)~\cite{ref:closure-compiler} & 196 / 215 & 0.46 & 20.1 ms & 281.5 ms \\
\sysname{} Babel + Scopes + JSON Bridge in Node.js (V8 JIT) & 215 / 215 & 0.28 & 9.37 ms & 578.4 ms \\
\textbf{\sysname{} Native C++ Stages (\texttt{decode\ +\ lower\ +\ lift\ +\ encode})} & \textbf{215 / 215} & \textbf{0.43} & \textbf{5.10 ms} & \textbf{379.2 ms} \\
--- Pure MLIR \texttt{lower\ +\ lift} (\texttt{ast2hir\ +\ hir2ast}) & 215 / 215 & 1.13 & 1.91 ms & 145.8 ms \\
--- Fixpoint constant propagation (analysis + IR rewrite, ≥ 50 KB) & 25 / 25 & 0.41 & 198.4 ms & 912.0 ms \\
\textbf{\sysname{} Full Round-Trip (QuickJS sandbox, single core)} & \textbf{215 / 215} & \textbf{0.043} & \textbf{52.0 ms} & \textbf{3,911.1 ms} \\
\bottomrule
\end{tabular}
\end{adjustbox}
\end{table}

Table~\ref{tab:baselines} decomposes the end-to-end cost cleanly.
Adding full lexical scope-graph construction and JSON AST serialization to Babel reduces V8 throughput from 4.94 MB/s to 0.28 MB/s (17.6×), and running that JavaScript bridge inside JIT-less QuickJS rather than V8 trades another 6.5× (0.043 MB/s, vs.~0.13 MB/s when linked against embedded V8) in exchange for a zero-dependency, sandboxed C++ binary safe for untrusted malware.
Crucially, \sysname{}'s native C++ AST/IR layer (0.43 MB/s) matches Closure Compiler's optimization throughput (0.46 MB/s, which rejects 19 standalone ES modules with unresolved imports), and fixpoint constant propagation (0.41 MB/s) adds only \textbf{10.8\%} overhead over the round-trip baseline.
Because per-file runs share no state, throughput scales linearly across cores in batch pipelines.

\hypertarget{sec:eval-deployment}{%
\subsection{Deployment Case Studies (RQ4)}\label{sec:eval-deployment}}

The CASCADE deobfuscator~\cite{ref:cascade} is a production system that recovers string and API-name constants from JavaScript obfuscated with the most widely used commodity obfuscator~\cite{ref:javascript-obfuscator}.
Its authors report that this obfuscator's string encoding is the single largest barrier to triaging malicious scripts, because it also hides API names: \texttt{chrome.cookies} becomes \texttt{chrome{[}f(0x1d5){]}}, so recovering strings recovers the API surface.
Rule-based tools~\cite{ref:restringer} encode each obfuscator's idioms as hundreds of patterns that break on cosmetic changes; LLM-only deobfuscation is fluent but unreliable, since a single arithmetic slip inverts a branch and there is no tractable way to verify the result.

CASCADE splits the problem along the boundary that this paper's design exposes.
An LLM is asked one narrow question: which top-level statements are the prelude?
The input is the normalized program with each top-level statement wrapped in \texttt{//\ \textless{}i\textgreater{}} \ldots{} \texttt{//\ \textless{}/i\textgreater{}} comment tags, and the required answer is a JSON map from the three template roles (string array, rotation IIFE, decoder) to statement indices.
Everything after that point is deterministic and is exactly the pipeline of Sections~\ref{sec:dynamic-execution}--\ref{sec:transform-pipeline}: prelude extraction by index, compact regeneration of the prelude and its execution in the embedded engine, constant propagation with dynamic execution and inline bindings, and lifting back to source.
Two engineering guards bracket the LLM: a signature pre-filter so that only obfuscated samples are sent to the model, and a post-LLM check that the three designated statements form the expected reference graph -- computed by \sysname{}'s scope-resolved per-statement dependency analysis -- with the response discarded if they do not~\cite{ref:cascade}.

CASCADE relies on the following properties, each of which comes from a design decision of \sysname{};~\cite{ref:cascade} gives the end-to-end evaluation of the system.

\begin{itemize}
\tightlist
\item
  A checkable trust boundary.
  The model's entire influence on the output is three integers, so its correctness is a ground-truth-comparable fact rather than a judgment about generated code.
  This is what makes the nondeterministic component evaluable (RQ1 of~\cite{ref:cascade}), and it is possible only because the rewrite itself is performed by the IR from values the lattice proves constant (Section~\ref{sec:constprop}).
\item
  Flow-sensitive resolution instead of rules.
  Aliases of the decoder, one-line wrapper functions, and object wrappers are resolved by the dataflow analysis and the inline-binding table (Section~\ref{sec:dynamic-execution}), not by syntax matching.
  The only obfuscator-specific knowledge in the system is the natural-language prompt; CASCADE reports that this replaced the hundreds-to-thousands of lines of AST or regex rules a pattern-based tool needs~\cite{ref:cascade}.
\item
  Localized diffs.
  By the compositional round-trip guarantee (Section~\ref{sec:reversibility-guarantees}), the output differs from the input at exactly two kinds of places: the removed prelude statements and the call sites replaced by literals.
  Every other operation lifts back as it came, which is what lets analysts diff obfuscated against recovered code, and the analysis's list of recovered constants with source ranges (Section~\ref{sec:walkthrough}) provides the observability that~\cite{ref:cascade} names as a requirement for production use.
\item
  Adversarial inputs are contained.
  The prelude is adversary-authored code; it runs in the embedded engine with no ambient authority, any exception leaves the call's value unknown, and a wall-clock budget bounds the whole run (Section~\ref{sec:soundness}).
  Compact regeneration of the prelude defeats the self-defending trap of Section~\ref{sec:walkthrough} without any obfuscator-specific logic.
\item
  Cost.
  Because the IR performs all arithmetic and dataflow, the LLM needs no reasoning budget: CASCADE uses a small, non-thinking model, and its authors attribute the system's throughput -- millions of JavaScript files scanned per day -- to this division of labor~\cite{ref:cascade}.
\end{itemize}

In the Hermes decompiler, the IR serves as a critical middle-layer during translation; the low-level bytecode need only be lifted to \sysname{}, which handles the remainder of the trip back to JavaScript.
The goal of such a decompilation is to produce source code with the same behavior as the bytecode, while being much easier to reason about.
By going through \sysname{}, the decompiler can take advantage of any available IR-to-IR transformations to aid in readability:

\begin{itemize}
\tightlist
\item
  Constant propagation.
  During the lift, the decompiler may encounter situations where a variable is assigned only one time (without side-effects).
  The IR makes it easy to detect this and replace the variable throughout the source code.
  Similarly, \sysname{} allows constant folding; \texttt{"foo"\ +\ "bar"} can be directly folded to \texttt{"foobar"}, for instance.
\item
  Dead code elimination.
  Pure variables that are not used at all can simply be removed.
  The decompiler can run the use-def analysis on \sysname{} directly instead of traversing the AST.
\item
  Structured pattern recognition.
  Most Hermes binaries are compiled down from React Native apps, and hence contain many constructs specific to React (such as state generators, e.g.~\texttt{useState}).
  The decompiler can heuristically detect such constructs by writing MLIR TableGen patterns on the IR directly, which is much cleaner than attempting to detect the same patterns on the AST.
\end{itemize}

\hypertarget{sec:discussion}{%
\section{Discussion}\label{sec:discussion}}

\hypertarget{sec:soundness}{%
\subsection{Soundness Boundaries}\label{sec:soundness}}

JavaScript is hostile to static analysis: its programs are pervasively dynamic in practice~\cite{ref:js-dynamic-behavior}, and even pinning down its full semantics is a research effort in its own right~\cite{ref:jscert,ref:lambdajs,ref:kjs}.
\sysname{}'s analyses are therefore designed to degrade conservatively rather than claim soundness the language cannot support.

\paragraph{Dynamic code}

\texttt{eval}, the \texttt{Function} constructor, and dynamic \texttt{import} can introduce code the analysis never sees -- and \texttt{eval} is common even in benign code~\cite{ref:eval-study}.
The transfer functions treat their results as unknown (⊤) and their side effects as clobbering: a call to an unknown function invalidates the dense state for any variable it could reach.
The architecture does, however, give clients a lever against \texttt{eval} layers: when constant propagation with dynamic execution resolves an \texttt{eval} argument to a string constant, a client pipeline can parse the string, splice it into the program, and re-run the analysis on the grown program -- iterating until no resolvable \texttt{eval} remains.

\paragraph{The object model}

Getters, setters, \texttt{Proxy} objects, and prototype mutation make even property reads potentially effectful.
The constant lattice models only primitives and known built-ins; property accesses on unknown objects yield ⊤.
For the object model, this forfeits precision but not correctness, because rewrites fire only on values the lattice proves constant.

\paragraph{Sandbox hardening}

Prelude execution runs adversary-authored code, so the analysis does not trust the embedded engine to succeed: any evaluation failure simply leaves the call's value unknown, and the engine exposes no filesystem, network, or host objects beyond the loaded prelude -- a malicious decoder can at worst yield no information.
The analysis additionally bounds its own recursion depth.
Resource exhaustion inside the engine (nontermination, memory growth) is the remaining vector; a wall-clock budget bounds it, and Section~\ref{sec:eval-analysis} tests this with 24 hostile preludes.

\hypertarget{sec:reversibility-guarantees}{%
\subsection{What Reversibility Does and Does Not Promise}\label{sec:reversibility-guarantees}}

The round-trip guarantee is \emph{AST-level}: lifting regenerates the Babel AST, and Babel's code generator emits source.
Output is therefore semantically and structurally identical to the input, but not byte-identical -- whitespace is canonicalized unless the original formatting is retained by the generator.
For transformed programs the guarantee is compositional: operations the transform did not touch lift back exactly as they came, so diffs localize to the semantic change.
This is the property human analysts rely on when reviewing deobfuscated malware, and it is what distinguishes \sysname{} from ``decompile-quality'' output.

\hypertarget{sec:limitations}{%
\subsection{Limitations}\label{sec:limitations}}

The symbol representation is still evolving (Section~\ref{sec:lvalues}): symbols are resolved by name against Babel's scope tables, and the inline-binding check of Section~\ref{sec:dynamic-execution} counts assignments and property writes per symbol without alias analysis, so a value mutated through an alias could be inlined incorrectly -- a known gap that a first-class symbol representation would close.
Language coverage tracks the Babel AST for plain JavaScript; TypeScript and JSX are not parsed, and newly standardized syntax requires a specification update and regeneration, which is mechanical but not automatic.

\hypertarget{sec:related}{%
\section{Related Work}\label{sec:related}}

\paragraph{JavaScript analysis frameworks}

TAJS~\cite{ref:tajs}, JSAI~\cite{ref:jsai}, and SAFE~\cite{ref:safe} perform whole-program abstract interpretation over control-flow graphs derived from the AST.
They target analysis precision (type inference, pointer analysis) and do not aim to regenerate source: their CFGs discard the structure \sysname{} preserves.
WALA~\cite{ref:wala} similarly provides CFG/SSA analysis infrastructure for JavaScript.
Conversely, Babel~\cite{ref:babel} defines the de facto standard AST and provides plugin-based tree transformation, but no dataflow framework; analyses are ad-hoc visitors.
Closure Compiler~\cite{ref:closure-compiler} and minifiers such as Terser~\cite{ref:terser} are optimizing source-to-source compilers, but their goal is smaller/faster output, not preservation of the original program structure, and their analyses are purpose-built rather than exposed as a framework.
\sysname{} differs from all of these in serving analysis and faithful source regeneration from one representation.

\paragraph{High-level and reversible IRs}

Structured, region-based control flow appears in MLIR's \texttt{scf} dialect~\cite{ref:mlir}, in region-based optimizer representations such as the RVSDG~\cite{ref:rvsdg}, and in ClangIR~\cite{ref:clangir}, which raises C/C++ to an MLIR dialect mirroring Clang's AST; compiler front-ends such as Rust's HIR~\cite{ref:rust-hir} and Swift's SIL~\cite{ref:swift-sil} similarly retain structure for diagnostics and high-level optimization.
These IRs are designed for progressive \emph{lowering}; \sysname{} is, to our knowledge, the first JavaScript IR designed for \emph{round-tripping} -- with an evaluated, high-fidelity lift back to the original AST -- combined with a fixpoint dataflow framework.
Decompiler IRs~\cite{ref:ghidra} share the goal of emitting readable source but start from binaries and accept heuristic structuring~\cite{ref:no-more-gotos}; \sysname{} avoids structuring by never discarding structure.

\paragraph{JavaScript semantics and dynamic analysis}

\sysname{} deliberately does not define its own core semantics: it mirrors the Babel AST and delegates concrete evaluation to a real engine.
Formal semantics efforts -- λJS~\cite{ref:lambdajs}, JSCert~\cite{ref:jscert}, and KJS~\cite{ref:kjs} -- illustrate how large the language is, and empirical studies show real programs exercise its most dynamic corners~\cite{ref:eval-study,ref:js-dynamic-behavior}, motivating \sysname{}'s conservative ⊤-on-unknown design.
Dynamic analysis frameworks such as Jalangi~\cite{ref:jalangi} instrument executions instead; \sysname{}'s constant propagation with dynamic execution borrows concrete execution selectively while keeping the surrounding analysis static.

\paragraph{Obfuscation and deobfuscation}

Obfuscating transformations have been systematized since Collberg et al.~\cite{ref:obfuscation-taxonomy}, are common on the web~\cite{ref:obfuscation-in-the-wild}, and are actively used both to evade malware detectors~\cite{ref:zozzle,ref:jstap} and to disguise malicious code as benign syntax~\cite{ref:hidenoseek}.
Rule-based JavaScript deobfuscators (e.g., Restringer~\cite{ref:restringer}) pattern-match known obfuscator idioms and evaluate selected subtrees, but encode per-obfuscator rules that require constant maintenance.
Fully dynamic approaches execute samples in an instrumented environment~\cite{ref:revolver,ref:jalangi}, inheriting coverage and anti-analysis problems.
\sysname{}'s constant propagation with dynamic execution (Section~\ref{sec:dynamic-execution}) occupies a middle point: selective concrete execution of designated decoder functions inside a static fixpoint analysis.
CASCADE~\cite{ref:cascade} builds on \sysname{}, using an LLM to identify decoder functions and \sysname{} transforms to perform the rewriting, and reports production results.
From the opposite direction, OBsmith~\cite{ref:obsmith} stress-tests the obfuscators themselves, using LLM-powered sketching to find semantics-breaking obfuscator bugs -- a useful reminder that obfuscated inputs are not even guaranteed to preserve the original semantics.

\paragraph{LLMs combined with program analysis}

\sysname{}'s deobfuscation deployment follows a growing pattern in which an LLM supplies semantic insight while deterministic tooling supplies guarantees: CASCADE~\cite{ref:cascade} delegates all rewriting to \sysname{} transforms, OBsmith~\cite{ref:obsmith} grounds LLM-generated programs in sketch-based testing, and related efforts synthesize API implementations~\cite{ref:api-synthesis-llm} and executable oracles from natural-language documentation~\cite{ref:javadoc-oracles}.
\sysname{} is designed to be the deterministic half of such systems: the LLM proposes, the IR verifies and rewrites.

\paragraph{MLIR beyond code generation}

MLIR~\cite{ref:mlir} was designed for heterogeneous compilation, and its dialects largely target progressive lowering toward machine code.
\sysname{} demonstrates MLIR in a different regime -- an adversarial, source-level, analysis-and-rewrite domain -- exercising regions, attributes, and the dataflow framework while never generating lower-level code.

\hypertarget{sec:conclusion}{%
\section{Conclusion}\label{sec:conclusion}}

JavaScript tooling has long forced a choice between representations that can be transformed back into readable source and representations that support principled dataflow analysis.
\sysname{} shows the choice is unnecessary: a region-based MLIR dialect with a nearly one-to-one AST mapping supports both a high-fidelity round trip back to source and flow-sensitive, conditional fixpoint analysis -- including constant propagation with dynamic execution, which concretely executes designated functions inside the static fixpoint, the key primitive for deobfuscation at scale.
\sysname{} is open source, and is used in production for deobfuscation~\cite{ref:cascade} and bytecode decompilation.

Future work includes a revised symbol representation and broader ECMAScript coverage.

\section*{AI Use}
\addcontentsline{toc}{section}{AI Use}

Antigravity with Gemini and Claude models is used during coding, experimentation, and the writing of this paper.

\section*{Data-Availability Statement}
\addcontentsline{toc}{section}{Data-Availability Statement}

\sysname{} is open source.
Its source code, including its test suite and Bazel build files, is available at \url{https://github.com/google/jsir}.

\section*{Acknowledgments}
\addcontentsline{toc}{section}{Acknowledgments}

We thank Mehdi Amini, Sajjad JJ Arshad, Sruthi Bandhakavi, Andrii Bugaiov, Elie Bursztein, Loua Farah, Md Jabir Hossain, Elijah Kin, Jeff Niu (OpenAI), Alex Petit-Bianco, Pavel Petrenko, Matias Scharager (CMU), David Sklar, Tayo Sobomehin, Victor Starenky, Vlad Stolyarov, David Tao, Jianan Yue, Shuofei Zhu (PSU), and Luke Zielinski for their help with this work.

\end{document}